\documentclass[preprint,12pt,authoryear]{elsarticle}

\usepackage{amsmath,amssymb,amsfonts}
\usepackage{amsthm}
\usepackage{bbm}
\usepackage{mathrsfs}

\usepackage[table]{xcolor}
\usepackage{textcomp}
\usepackage{graphicx}
\graphicspath{{Figures/}}
\usepackage[export]{adjustbox}
\usepackage{tikz}
\usetikzlibrary{tikzmark,calc}
\usepackage{eso-pic}
\definecolor{preprintmaroon}{HTML}{641E32}
\usepackage{booktabs}
\usepackage{multirow}
\usepackage{makecell}
\usepackage{tabularx}
\usepackage{longtable}
\usepackage{threeparttable}
\usepackage{csvsimple}

\usepackage{caption}
\usepackage{float}
\usepackage{placeins}
\usepackage{rotating}
\usepackage{pdflscape}
\usepackage{chngcntr}
\usepackage[title]{appendix}
\usepackage{manyfoot}
\usepackage{listings}
\usepackage[ruled,vlined]{algorithm2e}
\usepackage{enumitem}
\usepackage{xurl}

\usepackage[colorlinks=true,
            linkcolor=blue,
            citecolor=blue,
            urlcolor=blue]{hyperref}

\journal{International Journal of Forecasting}
\begin{document}
% First page only. Both elements sit outside the text layout.
\AddToShipoutPictureBG*{%
  \AtPageLowerLeft{%
    \raisebox{0.50\paperheight}[0pt][0pt]{%
      \makebox[\paperwidth][c]{%
        \rotatebox[origin=c]{25}{%
          \textcolor{preprintmaroon!25}{%
            \sffamily\bfseries\fontsize{52}{58}\selectfont PREPRINT%
          }%
        }%
      }%
    }%
  }%
}

\AddToShipoutPictureFG*{%
  \AtPageLowerLeft{%
    \raisebox{30mm}[0pt][0pt]{%
      \makebox[\paperwidth][c]{%
        \begingroup
        \setlength{\fboxsep}{6pt}%
        \setlength{\fboxrule}{0.5pt}%
        \fcolorbox{preprintmaroon}{preprintmaroon!5}{%
          \shortstack[c]{%
            \small\textcolor{preprintmaroon}{\textbf{Author preprint}}%
            \enspace\textperiodcentered\enspace{\small December 2026}\\[3pt]
            \small\itshape This manuscript is shared in advance of peer review.%
          }%
        }%
        \endgroup
      }%
    }%
  }%
}
\begin{frontmatter}



% \title{Extending attack–defence models: a cross-league comparison of covariates in bayesian football forecasting} %% Article title
 \title{Does recent match performance improve Bayesian football forecasts beyond Elo ratings? Evidence from five European leagues}


%% Authors

\author[inst1]{Sheikh Badar Ud Din Tahir\corref{cor1}}
\ead{sheikhbadaruddin.tahir@phd.units.it}

\author[inst1]{Roberto Macrì-Demartino}
% \ead{roberto.macridemartino@deams.units.it}

\author[inst1]{Leonardo Egidi}
% \ead{legidi@units.it}

\author[inst1]{Nicola Torelli}
% \ead{nicola.torelli@deams.units.it}

%% Corresponding author
\cortext[cor1]{Corresponding author}

\affiliation[inst1]{
    organization={Department of Economics, Business,
    Mathematics and Statistics ``Bruno de Finetti'',
    University of Trieste},
    addressline={Via Valerio 4/1},
    city={Trieste},
    postcode={34127},
    state={Friuli-Venezia Giulia},
    country={Italy}
}

%% Abstract
\begin{abstract}
\tikzmark{abstract-start}Measures of recent match performance are typically expected to improve football forecasts, even in models that already include team ratings. We test this expectation by comparing Bayesian goal models that add recent-form measures, Elo ratings, or both, to standard team-strength models. Recent-form measures, such as goal, shot, and corner differentials, are smoothed with exponentially weighted moving averages and adjusted for Elo differences. Using 12,533 matches from five major European leagues (2018/19-2024/25), we evaluate out-of-sample forecasts over four target seasons and horizons from half a season to one round, using only information available before each forecast origin. Elo ratings generally improve forecasts. Adding recent
performance indicators reduces the pooled Brier score
relative to Elo-only in 13 of the 15 league--window
comparisons, although the gains are generally modest. These findings suggest that the value of recent-form measures depends on the league and forecasting window, and should be assessed relative to rating-based forecasts rather than assumed.\tikzmark{abstract-end}
\end{abstract}


% \begin{highlights}
% \end{highlights}

%% Keywords

\end{frontmatter}



\section{Introduction}
\label{sec1}

%% Labels are used to cross-reference an item using \ref command.

% Section text. See Subsection \ref{subsec1}.
Forecasting football match outcomes has long been a central challenge in sports analytics, attracting substantial attention from statisticians, data scientists, and practitioners \citep{Schauberger2018, Durso2023, Egidi2025}. These predictive models are relevant across many sports including basketball \citep{Manner2016}, handball \citep{Felice2025}, volleyball \citep{Gabrio2021, EgidiNtzoufras2020}, tennis \citep{Ingram2019}, and several key applications such as performance evaluation, and betting market analysis \citep{Dmochowski2023}. Since goals are relatively rare and occur as discrete events in football, researchers have traditionally focused on modelling match scorelines directly.

Football forecasting models can be broadly divided into result-based
and goal-based models \citep{Egidi2021}. Result-based models specify the match outcome directly,
$O_n \in \{H,D,A\}$, where $H$, $D$, and $A$ denote a home win, draw,
and away win, respectively.
These models are useful for three-way prediction but do not describe
the scoreline itself. Goal-based models, instead, treat home and away
goals as count variables, denoted by $X_n$ and $Y_n$, respectively.
The resulting score distribution provides probabilities for
individual scorelines, from which the probabilities of home wins,
draws, and away wins can be obtained. 

Within the goal-based framework, Poisson models provide a standard
foundation for modelling football scores
\citep{Egidi2025,Penn2022}. Specifically, \citet{Maher1982} proposed the double Poisson (DP) model, in which the home and away goals are conditionally independent Poisson counts whose scoring intensities depend on team-specific
attack and defence effects. \citet{Dixon1997} extended this framework with the Dixon-Coles (DC) model,
which introduces a correction for low-scoring outcomes, while
\citet{Karlis2003} considered the bivariate Poisson (BVP) and diagonally
inflated bivariate Poisson (DIBP) models to accommodate score dependence and
draw frequencies. Alongside these extensions to the score distribution,
dynamic models allow latent attacking and defensive abilities to
evolve over time, reflecting changes in team strength within and
across seasons
\citep{Owen2011,Koopman2015,Koopman2019,Macri2026}.

Recent information can also be incorporated by assigning less weight
to older matches during estimation \citep{Dixon1997,Ley2019} or by
updating team ratings sequentially from match results and score
margins
\citep{Hvattum2010,Constantinou2013,Szczecinski2022,SzczecinskiRoatis2022}.
Other Bayesian football models have included match and
passing-network information as explanatory variables
\citep{Ievoli2023}. These approaches motivate an assessment of how
much recent match-performance indicators add when a model already
accounts for team strength through latent attack and defence
effects and Elo ratings. Since ratings are themselves updated from
past results, the predictive contribution of recent form needs to
be assessed relative to a rating-based specification. We examine
this contribution across leagues and forecasting windows.

The aim of this study is to provide a comparative assessment of
Bayesian goal-based models incorporating recent-performance indicators,
Elo ratings, or both. We consider a baseline attack-defence model
without additional covariates, a performance-only specification,
an Elo-only specification, and a combined specification.
Comparing these four specifications allows us to assess the
contribution of each source of information and, in particular,
whether recent performance improves forecasts beyond those obtained
using Elo ratings. The comparison with the Elo-only specification
is central to this assessment, since an improvement over the
baseline alone does not establish an additional benefit from
recent-performance indicators.

To represent recent form, we construct lagged measures from
match-performance indicators, including goal, shot, and corner
differentials, using exponentially weighted moving averages
(EWMAs), with decay parameters selected using the training data.
In the combined specification, the resulting home-away
differentials are regressed on the pre-match Elo-rating difference
using the training sample only. The residual measures are then
included alongside the rating difference, reflecting recent
performance relative to its estimated linear relationship with
rating-based team strength. Latent attack and defence effects are
estimated from the available training data at each forecast origin.

The empirical study uses 12,533 matches from five major European leagues,
namely the English Premier League (EPL), the German Bundesliga, the Spanish
La Liga, the Italian Serie~A, and the French Ligue~1, over seven seasons,
from 2018/19 to 2024/25. The first three
seasons provide the initial training period, and the subsequent
four seasons (2021/22-2024/25) are used for out-of-sample evaluation.
We compare four specifications: the baseline (vanilla), performance-only, Elo-only, and the full Elo-based covariate model (FECM). We consider three forecasting scenarios covering the second half of the season, the final three rounds, and the final round, with the training sample expanding across forecast origins. Forecasts are assessed using the Brier score \citep{Brier1950} and the ranked probability score
\citep{Epstein1969}. We also examine whether the relative predictive
performance of the specifications changes under alternative
goal-based models. Posterior predictive checks and
comparisons of latent team effects support the interpretation of
the results, while league-table simulations illustrate the
season-level implications of the forecasts.

The remainder of the paper proceeds as follows.
Section~\ref{sec2} reviews football score models and rating systems.
Section~\ref{sec3} presents the construction of the rating-informed
performance covariates. Section~\ref{sec5} specifies the Bayesian goal
models, prior distributions, and posterior prediction procedure. It then
describes the evaluation design and reports the model-assumption checks, predictive results, and league-table simulations. Section~\ref{sec6} discusses the findings, limitations, and directions for future research.

\section{Modelling approaches for football prediction} \label{sec2}
The growing availability of detailed match data has increased interest in
football outcome models \citep{Wheatcroft2021}. Goal-based count models
provide an interpretable link between team strength, scoring intensity, and
match outcomes. This section reviews goal-based count models, their
Bayesian hierarchical extensions, and the rating systems used to summarise
pre-match team strength.

\subsection{Poisson and related count models}
\label{sec:poisson_related_models}

Poisson-based approaches provide the foundation for many goal-based football models \citep{Egidi2025}. Early studies established that football scores can be represented using count distributions and that match outcomes contain a predictable structure \citep{Moroney1956,Hill1974}. This provided the basis for later models incorporating team strength, home advantage, score dependence, and additional performance information. For example, \citet{Maher1982} modelled home and away goals as conditionally independent Poisson random variables associated with team strengths.

Let \(X_n\) and \(Y_n\) denote the home and away goal counts in match \(n\),
where \(h_n\) and \(a_n\) denote the corresponding teams. Under the DP
model, we have that
\begin{equation}
X_n\mid\lambda_{1,n}
\sim \operatorname{Poisson}(\lambda_{1,n}),
\qquad
Y_n\mid\lambda_{2,n}
\sim \operatorname{Poisson}(\lambda_{2,n}),
\qquad
X_n\perp\!\!\!\perp Y_n
\mid\lambda_{1,n},\lambda_{2,n},
\label{eq:double_poisson_counts}
\end{equation}
where \(\lambda_{1,n}\) and \(\lambda_{2,n}\) are the expected numbers of
goals scored by the home and away teams, respectively. These scoring
intensities are linked to team-specific characteristics through a
log-linear specification, in which the expected scoring rate of each team
depends on its attacking strength and on the defensive weakness of its
opponent, that is
\begin{equation}
\begin{aligned}
\log(\lambda_{1,n}) &= \beta_0 + \delta
+ \beta^{\mathrm{att}}_{h_n}
+ \beta^{\mathrm{def}}_{a_n}, \\
\log(\lambda_{2,n}) &= \beta_0
+ \beta^{\mathrm{att}}_{a_n}
+ \beta^{\mathrm{def}}_{h_n},
\end{aligned}
\label{eq:scoring_intensities_classical}
\end{equation}
where \(\beta_0\) denotes a baseline scoring level, \(\delta\) captures the
home-field advantage, \(\beta^{\mathrm{att}}_j\) represents the attacking
effect of team \(j\), and \(\beta^{\mathrm{def}}_j\) represents the
defensive-weakness effect of team \(j\). Consequently, larger values of
\(\beta^{\mathrm{def}}_j\) correspond to weaker defensive performance.

\citet{Dixon1997} refined the DP model with a dependence correction for
low-scoring outcomes. They observed that the independence assumption fits
the \(0\text{-}0\), \(1\text{-}0\), \(0\text{-}1\), and \(1\text{-}1\)
scorelines poorly and, in particular, underestimates the frequency of
low-scoring draws. Their approach retains the Poisson marginal distributions
but adjusts the probabilities of these four scorelines. The adjusted probability is
\begin{equation*}
P(X_n=x,Y_n=y)
=
\tau_{\lambda_{1,n},\lambda_{2,n}}(x,y)\,
p(x;\lambda_{1,n})\,
p(y;\lambda_{2,n}),
\end{equation*}
where \(p(\cdot\,;\lambda)\) denotes the Poisson probability mass function
with mean \(\lambda\), and the correction factor is
\begin{equation*}
\tau_{\lambda_1,\lambda_2}(x,y)
=
\begin{cases}
1-\lambda_1\lambda_2\psi, & x=y=0,\\
1+\lambda_1\psi, & x=0,\ y=1,\\
1+\lambda_2\psi, & x=1,\ y=0,\\
1-\psi, & x=y=1,\\
1, & \text{otherwise}.
\end{cases}
\end{equation*}
The parameter \(\psi\) controls the dependence between low scores. When
\(\psi=0\), the model reduces to the DP model, while negative values
increase the probabilities of the \(0\text{-}0\) and \(1\text{-}1\)
scorelines and decrease those of \(1\text{-}0\) and \(0\text{-}1\).

\citet{Karlis2003} also questioned the independence assumption of the DP
model, since the scores of competing teams can be dependent. To allow for
positive correlation between the goal counts, they introduced the BVP
model, which preserves Poisson marginal distributions. In this framework, the goals scored by the home and away teams are modelled jointly, which allows a direct representation of their dependence structure.
The pair of goal counts \((X_n,Y_n)\) is then modelled using a BVP
distribution with parameters \(\lambda_{1,n}\), \(\lambda_{2,n}\), and
\(\lambda_{3,n}\). The first two parameters follow the log-linear
specification in Equation~\eqref{eq:scoring_intensities_classical}, while
\(\lambda_{3,n}\) is the covariance between the home and away goal counts
and induces dependence between the two scores. The marginal distributions
remain Poisson, with means \(\lambda_{1,n}+\lambda_{3,n}\) and
\(\lambda_{2,n}+\lambda_{3,n}\). Consequently, under the BVP model,
\(\lambda_{1,n}\) and \(\lambda_{2,n}\) no longer represent the expected
numbers of goals, which also depend on the shared component
\(\lambda_{3,n}\). The joint probability mass function
can be expressed as:
\begin{equation}
P(X_n=x,Y_n=y)
=
\sum_{w=0}^{\min(x,y)}
\frac{\lambda_{1,n}^{x-w}}{(x-w)!}
\frac{\lambda_{2,n}^{y-w}}{(y-w)!}
\frac{\lambda_{3,n}^{w}}{w!}
\exp\!\left[-(\lambda_{1,n}+\lambda_{2,n}+\lambda_{3,n})\right].
\label{eq:bvp_pmf}
\end{equation}

% The joint distribution of $(X_{i,n}, Y_{j,n})$ follows a bivariate Poisson distribution defined by three parameters $\lambda_{1,n}$, $\lambda_{2,n}$, and $\lambda_{3,n}$ as shown in eq.  \eqref{eq:eq4} and \eqref{eq:eq5}. The parameter $\lambda_{3,n}$ introduces dependence between the two goal counts, while the marginal distributions remain Poisson.

\subsubsection{Diagonal inflation for draw modelling} 
\label{sec:diagonal_inflation}
A common limitation of Poisson-based models is their tendency to underestimate
the frequency of draw outcomes when modelling the number of goals scored by
competing teams. To address this, \citet{Karlis2003}
proposed the DIBP model, which adds
probability mass to identical scorelines through an additional inflation
component. The probability mass function is
\begin{equation}
P(X_n=x_n,Y_n=y_n) =
\begin{cases}
(1-\omega)\,\mathrm{BVP}(x_n,y_n;\boldsymbol{\lambda}_n),
& x_n\neq y_n, \\[6pt]
(1-\omega)\,\mathrm{BVP}(x_n,y_n;\boldsymbol{\lambda}_n)
+\omega\,D(x_n;\boldsymbol{\xi}),
& x_n=y_n,
\end{cases}
\label{eq:diagonal_inflated_bp}
\end{equation}
where \(\mathrm{BVP}(x_n,y_n;\boldsymbol{\lambda}_n)\) denotes the BVP probability mass function in~\eqref{eq:bvp_pmf}, \(\omega\in[0,1]\) controls
the degree of inflation assigned to drawn scorelines, and
\(D(x_n;\boldsymbol{\xi})\) is a discrete distribution over the diagonal
scorelines.

\subsection{Bayesian hierarchical models}
\label{sec:bayesian_hierarchical}

The models above are typically estimated by maximum likelihood, with
separate attack and defence parameters for each team. \citet{Baio2010}
proposed a Bayesian hierarchical version of the double Poisson model, in
which the attack and defence effects are exchangeable draws from common
distributions whose scales are estimated from the data. The hierarchical
structure produces partial pooling, so that the effects of teams with
limited information are shrunk towards the league average. However, the
same mechanism can shrink the effects of very strong or very weak teams too
strongly. \citet{Baio2010} addressed this with a mixture of three
Student-\(t\) components for the team effects, corresponding to bottom,
mid-table and top teams. 
%Heavy-tailed distributions alone offer a simpler
% way of limiting this shrinkage, since they allow extreme effects to depart
% from the league average when the data support it.

Subsequent Bayesian models have extended this framework in several
directions. Dynamic specifications allow the team effects to evolve over
time \citep{Owen2011,Macri2026}, while other studies incorporate additional
information, such as passing-network indicators \citep{Ievoli2023} or
player abilities \citep{Whitaker2021}. The same hierarchical construction
has also been applied in other sports, including volleyball
\citep{EgidiNtzoufras2020,Gabrio2021}. The specifications compared in this
paper retain the hierarchical attack and defence effects of
\citet{Baio2010} and add the rating and performance covariates to the
log-linear predictor.

\subsection{Team ratings and recent performance}
\label{sec:ratings_recent_performance}
Football forecasting models generally incorporate information that encapsulates the relative strength of the competing teams. Rating systems translate previous match results into numerical measures of team strength that are updated as new matches are played. Elo ratings are particularly useful because each update depends on both the observed result and its pre-match expectation \citep{Hvattum2010}. Unexpected results produce larger rating changes than results that were
already considered likely. Consequently, Elo ratings have been widely used as
predictors of football match outcomes.

For match \(n\), the pre-match Elo-rating difference is defined as
\begin{equation}
\mathrm{EloDiff}_n
=
\mathrm{Elo}^{\mathrm{pre}}_{h_n,n}
-
\mathrm{Elo}^{\mathrm{pre}}_{a_n,n},
\label{eq:elodiff}
\end{equation}
where \(h_n\) and \(a_n\) denote the home and away teams, respectively.
A positive value indicates that the home team has the higher pre-match rating,
while negative values indicate a rating advantage for the away team. Only
ratings available before match \(n\) are used.

Although Elo ratings deal with the broader differences in team strength, a single
rating may not represent specific dimensions of recent match performance. For
example, a team may retain a relatively high rating while experiencing a recent
decline in shooting activity, goal balance, or first-half performance. This
motivates considering recent match information alongside the pre-match
rating difference.

The importance of recent observations has previously been recognised in
football forecasting. \citet{Dixon1997} assigned greater weight to recent
matches when estimating Poisson score models, while \citet{Ley2019} used time
depreciation when estimating current team-strength rankings. Related studies
have incorporated the margin of victory into rating systems.
\citet{Szczecinski2022} included margin of victory in an Elo-type rating
procedure, while \citet{SzczecinskiRoatis2022} examined goal-difference
weighting within the FIFA rating framework.

These approaches incorporate recent information through observation weights or updates to an overall measure of team strength. Here, we analyze whether separate, lagged performance indicators provide
additional predictive information alongside Elo ratings, and whether their contribution varies across leagues and forecasting windows.

Building on this literature, the present study applies EWMA smoothing to multiple team-level performance indicators. The resulting lagged home-away differentials are adjusted for their training-estimated relationships with the pre-match Elo-rating difference. Recency is thus incorporated through the construction of the covariates rather than through weights in the score-model likelihood. The residual measures express recent performance relative to the relationship with Elo-rating differences estimated in the training
sample. The complete construction is presented in Section~\ref{sec:covariate_construction}.

\section{Methods} \label{sec3} 

In this section, we construct lagged measures of recent form from six
match-performance indicators and express them as home-away differentials.
Training-sample regressions on the Elo-rating difference then give their
rating-adjusted versions.
Specifically, the construction is repeated at each forecast origin, and the decay
parameters, rating-adjustment coefficients, and standardisation terms are
estimated from the corresponding training sample only. Team ratings and
covariates remain fixed throughout the held-out period, and at each
subsequent origin the training sample expands to include all matches
completed before it.

\subsection{Match-performance indicators}
\label{sec:performance_indicators}

For each completed match, the data are arranged as a team-level panel with one record for the home team and one for the away team. Let \(z_{j,t}^{(m)}\) denote the observed value of performance indicator \(m\) for team \(j\) in
the \(t\)-th match of its ordered match history. Each indicator is defined from the perspective of the team represented by that record and is oriented so that a larger value indicates more favourable performance.

The selected indicators represent different aspects of team performance:
goal difference, total-shots, shots-on-target, corner difference,
half-time goal difference, and disciplinary record. The first five indicators are calculated as the team's statistic minus its opponent's statistic. The disciplinary indicator instead uses the
team's own weighted card count, with its sign reversed. The match-performance indicators are defined below. Each definition refers to the statistic observed in one completed match. In other words, when forecasting a fixture, only values from the teams' earlier matches are used.

\begin{itemize}
\item Goal difference (GD).
Goals scored by the team minus goals scored by its opponent in a completed match. It
represents the team's match-level goal margin.

\item Shot difference (ShotDiff).
Shots attempted by the team minus shots attempted by its opponent. It
represents the balance of shooting activity between the two teams.

\item Shots-on-target difference (TargetDiff).
Shots on target recorded by the team minus those recorded by its opponent.
It represents the balance of on-target shooting activity.

\item Corner difference (CornerDiff).
Corners won by the team minus corners won by its opponent. It represents
the team's relative corner-winning activity.

\item Half-time goal difference (HTGD).
Goals scored by the team before half-time minus goals conceded before
half-time. It represents the team's match-level goal margin at half-time.

\item Discipline.
The disciplinary indicator combines the yellow and red cards received by the
team, with red cards assigned three times the weight of yellow cards. Its sign
is reversed so that a larger value indicates a lower disciplinary burden \citep{UEFAFairPlay}. The weighting is adopted as a conventional disciplinary index rather than estimated to optimise predictive performance.
\end{itemize}

% \item \textbf{Discipline}
% The disciplinary indicator is defined as
% \(z_{j,t}^{(\mathrm{Disc})}=-(YC_{j,t}+3RC_{j,t})\),
% where \(YC_{j,t}\) and \(RC_{j,t}\) denote the yellow and red cards
% received by team \(j\) in match \(t\). A larger value therefore
% indicates a lower disciplinary burden. The weighting is fixed rather
% than estimated to optimise predictive performance.
% \end{itemize}

\subsection{Construction of rating-informed covariates}
\label{sec:covariate_construction}

Let \(c\) denote a forecast origin, with training set \(\mathcal{T}_c\) and held-out set \(\mathcal{H}_c\).
The observed performance indicators cannot be used to predict the same match because they become available only after it
has been completed. Previous football forecasting studies have given greater weight to recent matches when estimating
team strength \citep{Dixon1997,Ley2019}. Here, we incorporate recency weighting through the construction of performance covariates rather than when fitting the goal models. We combine observations from earlier matches into lagged recent-performance measures using an EWMA \citep{Hunter1986,Boshnakov2017,Holmes2024}.
% Instead, observations from earlier matches are combined
% into lagged recent-performance measures using an EWMA \citep{Hunter1986}. Exponential recency weighting has previously been used in football forecasting \citep{Dixon1997,Boshnakov2017,Holmes2024}. 

More closely related to the present construction, \citet{Wheatcroft2020} introduces the GAP rating system, which recursively updates ratings using match statistics such as shots and corners. In another paper, \citet{Wheatcroft2021} selected the update parameters based on how accurately the ratings predicted the corresponding match statistics.

After team \(j\)'s \(t\)-th completed match, the EWMA for indicator \(m\) is
updated as
\begin{equation}
F_{j,t}^{(m)}(\rho)
=
\rho z_{j,t}^{(m)}
+
(1-\rho)F_{j,t-1}^{(m)}(\rho),
\label{eq:ewma_form}
\end{equation}
where \(\rho\in(0,1)\) is the weight assigned to the most recently completed
match. The first observed value initialises the recursion,
\(F_{j,1}^{(m)}=z_{j,1}^{(m)}\). A larger value of \(\rho\) produces a more
responsive form measure, while a smaller value retains more of the
accumulated match history. Only the state \(F_{j,t-1}^{(m)}(\rho)\), available before the team's
\(t\)-th match, is used to predict that match.

For each indicator \(m\) and forecast origin \(c\), the decay weight is
selected using only the training data available at that origin. We consider
the grid
\[
\mathcal{R}=\{0.05,0.10,\ldots,0.95\}.
\]

This grid spans values from \(0.05\) to \(0.95\). Values near zero produce a
slowly changing recent-performance measure, while values near one place
almost all the weight on the most recently completed match. The limits
represent long- and short-memory behaviour while excluding the boundary cases
of zero and one. The increment of \(0.05\) provides a regular comparison
without implying unnecessary precision.

Let \(\mathcal{I}_c\) denote the eligible team-match records in the training
sample for which both the lagged form measure and the goal difference in the
corresponding match are available. Goal difference is used as the selection target because it provides a common directional measure of match performance and is directly related to the two goal counts modelled subsequently. Pearson correlation provides a scale-independent criterion that
can be applied consistently to all six indicators. For each candidate value
\(\rho\), it is calculated as
\[
r_{m,c}(\rho)
=
\operatorname{Cor}_{(j,t)\in\mathcal{I}_c}
\left[
F_{j,t-1}^{(m)}(\rho),
z_{j,t}^{(\mathrm{GD})}
\right].
\]
Because all indicators are orientated so that larger values represent more
favourable performance, the signed correlation is maximised:
\[
\rho_{m,c}^{*}
=
\underset{\rho\in\mathcal{R}}{\arg\max}\;
r_{m,c}(\rho).
\]
For example, when selecting the decay weight for shot difference at forecast origin
\(c\), an EWMA series is recalculated for each value of \(\rho\) in the grid.
For each value, the measures available before the training matches are correlated with the goal differences subsequently observed in those matches. The value of \(\rho\) producing the largest signed correlation is selected. These steps are repeated for each indicator at every forecast origin. Once
selected, the decay weight remains fixed throughout the corresponding
held-out window. Held-out outcomes and forecast scoring rules are not used in
the selection. Selecting the decay weights independently of the goal-based model ensures that the same covariates are used under the DP, DC, BVP, and DIBP models, thereby
preserving a like-for-like comparison.

Across the five leagues scenarios, the six indicators and 12 forecast origins per league produced 360 decay-weight selections.
The selected weights were generally small such as the
\(\rho=0.05\) was selected 112 times, \(\rho=0.10\) 234 times and \(\rho=0.15\) 13 times. The only exception was the Ligue~1 discipline indicator at the 2021/22 second-half origin, for which \(\rho=0.95\) provided the
least negative training correlation.
For match \(n\), let \(h_n\) and \(a_n\) denote the home and away teams,
respectively, and let \(t_j(n)\) denote the position of match \(n\) in the
ordered match history of team \(j\in\{h_n,a_n\}\). For a training match, the
lagged form of team \(j\) is
\[
\widetilde F_{j,n}^{(m)}
=
F_{j,t_j(n)-1}^{(m)}\bigl(\rho_{m,c}^{*}\bigr).
\]
For a held-out fixture, it is the state after the last match of team \(j\)
completed before the forecast origin,
\(\widetilde F_{j,n}^{(m)}=F_{j,T_{j,c}}^{(m)}(\rho_{m,c}^{*})\), where
\(T_{j,c}\) is the number of matches of team \(j\) completed before \(c\).
The two team-level measures are combined into the home-away differential
\begin{equation*}
D_n^{(m)}
=
\widetilde F_{h_n,n}^{(m)}
-
\widetilde F_{a_n,n}^{(m)}.
\end{equation*}
A positive value indicates more favourable recent form for the home team,
while a negative value favours the away team.

For established teams, the EWMA state is carried across season boundaries to
preserve the available performance history. When either team has no previous
recorded match from which to construct a lagged form measure, the complete
home-away differential is assigned the neutral value zero. These observations
are retained in the training-sample rating regression. After the team's first
completed match, its observed indicator value initialises the EWMA and becomes
available for its next match.

Under the fixed-origin forecasting design \citep{Tashman2000}, the team-form
states and ratings available at forecast origin \(c\) remain fixed throughout
\(\mathcal{H}_c\). For each held-out fixture, the differential is
constructed by pairing the frozen states of the home and away teams.
Consequently, it can vary across fixtures even though the underlying team
states are not updated.

The form differentials may still reflect persistent differences in team
quality. For each indicator \(m\), the following rating regression is
therefore estimated using the training set:
\begin{equation}
D_n^{(m)}
=
\kappa_{0,c}^{(m)}
+
\kappa_{1,c}^{(m)}R_n
+
u_n^{(m)},
\qquad n\in\mathcal{T}_c,
\label{eq:rating_adjustment}
\end{equation}
where \(D_n^{(m)}\) is the home-away differential for indicator \(m\),
\(\kappa_{0,c}^{(m)}\) is the regression intercept, and
\(\kappa_{1,c}^{(m)}\) is the slope relating the form differential to the
Elo-rating difference. The variable \(R_n\) denotes the home-away Elo-rating difference.
For training matches, it uses ratings available before the corresponding
match. For held-out fixtures, it uses ratings frozen at forecast
origin \(c\). The term \(u_n^{(m)}\) is the regression residual. The regression is estimated separately for each
indicator and forecast origin using matches \(n\in\mathcal{T}_c\). The corresponding residual covariate is
\begin{equation}
Z_n^{(m)}
=
D_n^{(m)}
-
\left(
\widehat{\kappa}_{0,c}^{(m)}
+
\widehat{\kappa}_{1,c}^{(m)}R_n
\right).
\label{eq:rating_informed_residual}
\end{equation}

For held-out matches, Equation~\eqref{eq:rating_informed_residual}
uses the coefficients estimated from \(\mathcal{T}_c\).
In the second-half scenario, this provides a common training-based
reference for interpreting performance differences across the remaining
fixtures, without using held-out outcomes. This interpretation assumes that the relationship between performance differentials and Elo-rating differences remains approximately stable over the forecasting window. Because the adjustment is fixed at the forecast origin, it does not capture subsequent changes in this relationship.

A positive residual indicates that the home team's recent-performance advantage is greater than expected
from the rating difference, while a negative residual indicates less
favourable performance than the ratings suggest.

The residual covariates are orthogonal to the Elo-rating difference within
the training sample used to estimate the regression. This property need not
hold in the held-out sample, where the residuals represent departures from
the relationship between recent performance and Elo-rated strength estimated
from the training data.

Before standardisation, the six residual covariates and the Elo-rating
difference form
\[
\mathbf{q}_n
=
\left(
Z_n^{\mathrm{GD}},
Z_n^{\mathrm{Shot}},
Z_n^{\mathrm{Target}},
Z_n^{\mathrm{Corner}},
Z_n^{\mathrm{HTGD}},
Z_n^{\mathrm{Disc}},
R_n
\right).
\]
Each component \(\ell=1,\ldots,7\) is standardised using its training-sample
mean and standard deviation,
\begin{equation}
x_{n,\ell}
=
\frac{q_{n,\ell}-\overline q_{\ell,c}}{s_{\ell,c}},
\qquad \ell=1,\ldots,7,
\label{eq:covariate_standardisation}
\end{equation}
where \(\overline q_{\ell,c}\) and \(s_{\ell,c}\) are calculated from
\(\mathcal{T}_c\) and applied unchanged to \(\mathcal{H}_c\). The resulting
standardised covariate vector for match \(n\) is
\[
\mathbf{x}_n=(x_{n,1},\ldots,x_{n,7})^\top.
\]
It contains the six rating-adjusted performance covariates and the pre-match
Elo-rating difference. Collectively, these variables form the covariate vector of the full
specification used in the goal model.

For the forecasting comparison, we consider four specifications. The vanilla
model includes no covariates. The performance-only specification uses the six
lagged home-away performance differentials without the Elo-rating difference,
and the Elo-only specification uses the Elo-rating difference alone. The full
Elo-based covariate model (FECM) combines the six rating-adjusted performance
covariates with the Elo-rating difference. In every specification containing
covariates, the means and standard deviations used for standardisation are
calculated from the training sample and applied unchanged to the held-out
sample.

\begin{algorithm}[htbp!]
\small
\caption{Construction of rating-informed match-performance covariates}
\label{alg:rating_informed_covariates}

\KwIn{Chronologically ordered training matches and their observed
statistics; held-out fixture ids; forecast origin \(c\);
dated ratings; grid
\(\mathcal{R}=\{0.05,0.10,\ldots,0.95\}\)}
\KwOut{Standardised covariate vectors \(\mathbf{x}_n\)
for \(n\in\mathcal{T}_c\cup\mathcal{H}_c\)}

\textbf{Stage 1: Team-match indicators}\;
Create one record per team and completed training match\;
Calculate the six indicators \(z_{j,t}^{(m)}\), oriented so
that larger values represent more favourable performance\;

\textbf{Stage 2: Training-only weight selection}\;
\For{each indicator \(m\)}{
    \For{each \(\rho\in\mathcal{R}\)}{
        Compute each team's EWMA chronologically using matches completed
before forecast origin \(c\)\;
        Calculate the signed Pearson correlation
        \(r_{m,c}(\rho)\) between the lagged value
        \(F_{j,t-1}^{(m)}(\rho)\) and the goal difference
        \(z_{j,t}^{(\mathrm{GD})}\), using records where both are available\;
    }
    Select \(\displaystyle
    \rho_{m,c}^{*}
    =\underset{\rho\in\mathcal{R}}{\arg\max}\,
    r_{m,c}(\rho)\), choosing the smallest grid value
    if correlations are tied\;
}

\textbf{Stage 3: Match-level differences}\;
Construct training performance differences using each team's
lagged EWMA with the selected weight\;
Construct training Elo differences using ratings dated
before each match date\;
At origin \(c\), store each team's EWMA after its last
completed training match and its latest Elo rating dated
strictly before the forecast-origin date\;
For each held-out fixture, join these frozen states by home
and away team identity and calculate the corresponding
performance and Elo differences\;
In either set, if either team has no previous performance
record available at the relevant cutoff, set
\(D_n^{(m)}=0\) for all six indicators\;
Stop if a required Elo rating is missing or ambiguous\;

\textbf{Stage 4: Rating adjustment}\;
\For{each indicator \(m\)}{
    Regress \(D_n^{(m)}\) on \(R_n\), including an intercept,
    using \(\mathcal{T}_c\) only\;
    Calculate \(Z_n^{(m)}\) as the observed differential
    minus its fitted rating-based value, applying the same
    coefficients to both sets\;
}

\textbf{Stage 5: Standardised covariates}\;
Combine the six residual covariates with \(R_n\) to form
\(\mathbf{q}_n\)\;
Calculate component-wise means and standard deviations
using \(\mathcal{T}_c\) only\;
Apply these quantities unchanged to both sets to obtain
\(\mathbf{x}_n\)\;

\Return{\(\mathbf{x}_n\) for every training and held-out match}\;
\end{algorithm}
\section{Application} \label{sec5}
Our analysis uses 12,533 matches from the EPL, the Bundesliga, La Liga,
Serie~A, and Ligue~1. The data cover seven seasons, from 2018/19 to 2024/25,
and include the match scores and the performance indicators described in
Section~\ref{sec:performance_indicators}. We compare
four Bayesian hierarchical goal-model specifications. First, we consider the
vanilla specification \citep{Baio2010}, which includes a common scoring
baseline, home advantage, and hierarchical attack and defence effects. We also
include the Elo-only specification, which adds the pre-match Elo-rating
difference, and the performance-only specification, which includes only the
six lagged home-away performance differentials. Finally, FECM combines the
Elo-rating difference with the six rating-adjusted performance covariates
as described in Section~\ref{sec:covariate_construction}. The comparison
between FECM and the Elo-only specification measures the additional
contribution of recent performance, while the comparison with the vanilla
model measures the joint contribution of ratings and performance. All four specifications are evaluated across the four target seasons
(2021/22--2024/25) under both the DP and DC models.

We use the DP model as the reference for the main comparison and the DC model to assess the robustness of the results. Additional predictive comparisons under the BVP and DIBP models described in Section~\ref{sec:poisson_related_models} are reported in Section~S4 of the Supplementary Material for the final three rounds and the final round of the
2024/25 season. For all goal-based models and for match \(n\), with home team \(h_n\) and
away team \(a_n\), the log-linear specification in
Equation~\eqref{eq:scoring_intensities_classical} is extended by adding the
covariate effect \(\mathbf{x}_n^\top\boldsymbol{\gamma}\) to the home
log-intensity and subtracting it from the away log-intensity, that is
\begin{equation}
\begin{aligned}
\log \lambda_{1,n}
&=
\beta_0
+
\delta
+
\beta^{\mathrm{att}}_{h_n}
+
\beta^{\mathrm{def}}_{a_n}
+
\mathbf{x}_n^\top\boldsymbol{\gamma},
\\
\log \lambda_{2,n}
&=
\beta_0
+
\beta^{\mathrm{att}}_{a_n}
+
\beta^{\mathrm{def}}_{h_n}
-
\mathbf{x}_n^\top\boldsymbol{\gamma},
\end{aligned}
\label{eq:goal_intensities}
\end{equation}
where \(\mathbf{x}_n\) contains the covariates of the corresponding specification, standardised as in Equation~\eqref{eq:covariate_standardisation},
and \(\boldsymbol{\gamma}\) contains their effects. Because each element of \(\mathbf{x}_n\) is a
home-minus-away comparison, a positive value of
\(\mathbf{x}_n^\top\boldsymbol{\gamma}\) increases the home scoring intensity
and decreases the away scoring intensity. The vanilla model sets
\(\mathbf{x}_n^\top\boldsymbol{\gamma}=0\), and the other specifications
differ only in the covariates included in \(\mathbf{x}_n\).

At each forecast origin, FECM admits the same linear predictors as a
specification that includes the six unadjusted performance differentials
and the Elo-rating difference \(R_n\). This equivalence follows because
\(R_n\) is retained in both specifications, the rating adjustment and
standardisation in Equations~\eqref{eq:rating_informed_residual}
and~\eqref{eq:covariate_standardisation} are affine transformations fixed
at that origin, and the resulting constant, which enters the two
log-intensities with opposite signs, is absorbed by \(\beta_0\) and
\(\delta\). Assigning the same prior distributions to the coefficients in
each parametrisation can nevertheless yield different posterior
predictions. We use the adjusted parametrisation because, under this
parametrisation, a one-unit increase in a standardised performance
covariate corresponds to an increase of one residual standard deviation in
recent form relative to the level expected from the Elo-rating difference.
Consequently, the comparison with the Elo-only specification assesses
whether these departures from the rating-based expectation improve
prediction.

To ensure identifiability, a sum-to-zero constraint
\citep{Baio2010, Owen2011} is imposed on the team effects at each forecast
origin
\begin{equation}
\sum_{j\in\mathcal{J}_c}\beta_j^{\mathrm{att}}=0,
\qquad
\sum_{j\in\mathcal{J}_c}\beta_j^{\mathrm{def}}=0,
\label{eq:sum_to_zero}
\end{equation}
where \(\mathcal{J}_c\) denotes the set of teams represented in the training
sample at forecast origin \(c\).

The models are implemented in the probabilistic programming language Stan
\citep{Carpenter2017} and estimated with the No-U-Turn Sampler via the R
package \texttt{cmdstanr} \citep{Gabry2024cmdstanr}. For posterior sampling,
we run four independent chains, each consisting of 4,000 iterations, with the
initial 2,000 iterations discarded as warm-up. The Bayesian specification is completed using weakly informative priors
\citep{Gelman2006, Gelman2008}. The attack and defence parameters are assigned
zero-location Student-\(t\) priors, that is
\[
\beta_j^{\mathrm{att}} \mid \sigma_{\mathrm{att}}
\sim t_4(0, \sigma_{\mathrm{att}}),
\qquad
\beta_j^{\mathrm{def}} \mid \sigma_{\mathrm{def}}
\sim t_4(0, \sigma_{\mathrm{def}}),
\qquad j \in \mathcal{J}_c,
\]
where \(t_{\nu}(0, s)\) denotes the Student-\(t\) distribution with \(\nu\)
degrees of freedom, location 0, and scale \(s\). The hierarchical scales are
modelled as
\[
\sigma_{\mathrm{att}}, \sigma_{\mathrm{def}} \sim t_{3}^{+}(0, 1),
\]
where \(t_{\nu}^{+}(0, s)\) denotes the corresponding half Student-\(t\)
 distribution. Finally, the common log-scoring baseline, the home-advantage
effect, and each element \(\gamma_\ell\) of the covariate coefficient vector
\(\boldsymbol{\gamma}\) are assigned
\[
\beta_0, \; \delta, \; \gamma_\ell \sim \mathrm{N}(0, 1^2).
\]

\subsection{Assessment of model assumptions}
\label{sec:likelihood_assumptions}
\begin{figure}[!htbp]
\centering
\includegraphics[width=0.99\textwidth]
{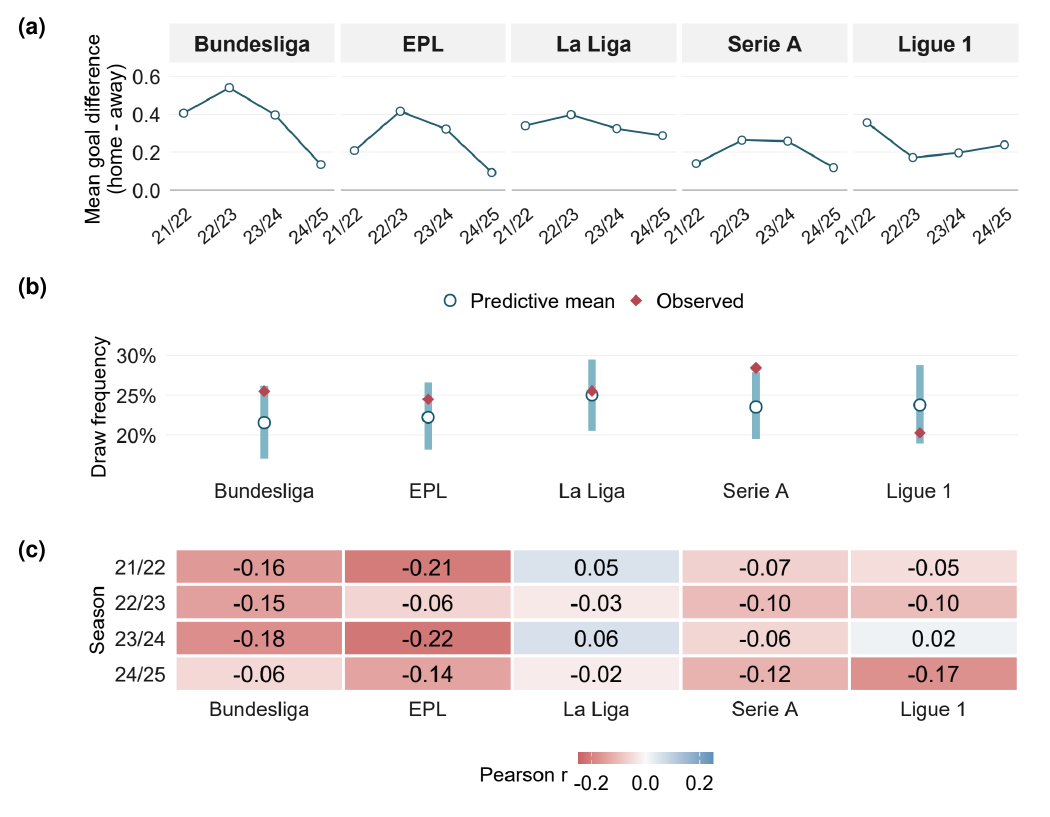}
\caption{Cross-league goal diagnostics for 2021/22-2024/25.
(a) Mean home-minus-away goal difference.
% (b) Home- and away-goal variance-to-mean ratios, with a reference line at one.
(b) Observed draw proportions in 2024/25 (diamonds), with posterior
predictive means (circles) and 95\% posterior predictive intervals from
FECM under the double-Poisson model.
(c) Pearson correlations between home and away goals.}
\label{fig:ppc_fullseason}
\end{figure}

Before presenting the predictive results, we examine the empirical properties
of the data that are relevant to the goal-based models considered, across the
five leagues and the four target seasons.
Figure~\ref{fig:ppc_fullseason}A displays the mean home-minus-away goal
difference, which is positive in every league and season but varies in magnitude over time. Figure~\ref{fig:ppc_fullseason}B presents posterior predictive checks of
the draw frequency in the 2024/25 season. For this check, FECM under the DP
model is fitted to all matches up to the end of the 2024/25 season, and draws are
simulated for the same 2024/25 matches. The discrepancy is summarised by the upper-tail posterior predictive
p-value (PPP), that is the proportion of posterior predictive simulations
whose draw frequency is at least as large as the observed one. The observed draw frequency is reproduced most closely in La Liga, where the
PPP is \(0.43\). In Serie~A, the Bundesliga, and the EPL, the model
underpredicts draws, most clearly in Serie~A and to a lesser extent in the
other two leagues, with PPPs of \(0.02\), \(0.06\), and \(0.16\),
respectively. Conversely, in Ligue~1 it overpredicts draws, with a PPP of
\(0.93\). 

Figure~\ref{fig:ppc_fullseason}C shows that the Pearson correlations
between home and away goals vary in magnitude across leagues and seasons and
are predominantly negative, particularly in the Bundesliga and the EPL. 

% Figure~\ref{fig:ppc_fullseason}B reports the
% variance-to-mean ratios of home and away goals, which lie both above and
% below one. Because these ratios are computed across matches with different
% scoring intensities, they describe the dispersion of the observed counts
% rather than directly testing the conditional Poisson assumption.

\FloatBarrier
\subsection{Predictive performance}
\label{sec:posterior_prediction}
Out-of-sample performance is evaluated over four target seasons, from
2021/22 to 2024/25, using the expanding-window and fixed-origin design
described in Section~\ref{sec3}. For each target season, forecasts are
produced for three held-out windows, namely the second half of the season,
the final three rounds, and the final round. At each forecast origin \(c\),
every model is estimated on the training set \(\mathcal{T}_c\), which
contains all matches played before \(c\).

Forecasts are obtained from the posterior predictive distribution, which
accounts for the uncertainty in both the model parameters and the future
scoreline. For a held-out match \(n\in\mathcal{H}_c\), the posterior
predictive distribution of the home and away goals is
\begin{equation*}
p\left(
\widetilde{X}_{n},\widetilde{Y}_{n}
\mid \mathcal{T}_c,\mathbf{x}_n
\right)
=
\int
p\left(
\widetilde{X}_{n},\widetilde{Y}_{n}
\mid \boldsymbol{\theta},\mathbf{x}_n
\right)
p\left(
\boldsymbol{\theta}\mid\mathcal{T}_c
\right)
\,d\boldsymbol{\theta},
\label{eq:posterior_predictive_scoreline}
\end{equation*}
where \(\boldsymbol{\theta}\) is the vector of model parameters, 
\(\mathbf{x}_n\) is the covariate vector of match \(n\) available at the
forecast origin, and \(\widetilde{X}_{n}\) and \(\widetilde{Y}_{n}\) denote
the predicted home and away goal counts.

For each retained posterior draw, we compute the probabilities of a home
win, a draw, and an away win under the fitted model and then average them
across draws
\begin{equation}
\widehat p_{k,n}
=
\frac{1}{S}\sum_{s=1}^{S}
p_k\!\left(\boldsymbol{\theta}^{(s)},\mathbf{x}_n\right),
\qquad k\in\{H,D,A\},
\label{eq:posterior_outcome_probabilities}
\end{equation}
where \(\widehat p_{k,n}\) denotes the predicted probability of outcome
\(k\) for match \(n\), with \(k\in\{H,D,A\}\) corresponding to a home win,
a draw, and an away win, \(p_k(\boldsymbol{\theta}^{(s)},\mathbf{x}_n)\) is
the probability of outcome \(k\) at posterior draw \(s\), and \(S\) is the
number of retained draws. Since the three probabilities sum to one at
every draw, their averages do as well, and each held-out match receives a
predictive probability distribution over the three outcomes.

\subsubsection{Out-of-sample metrics}
\label{sec:oos_metrics}
Forecasts are evaluated primarily with the Brier score \citep{Brier1950},
defined as
\begin{equation}
\mathrm{BS}
=
\frac{1}{N}
\sum_{n=1}^{N}
\sum_{k\in\{H,D,A\}}
\left(\widehat p_{k,n}-o_{k,n}\right)^2,
\label{eq:brier}
\end{equation}
where \(\widehat p_{k,n}\) is the predicted probability of outcome \(k\) for
the \(n\)-th held-out match, obtained from
Equation~\eqref{eq:posterior_outcome_probabilities},
\(o_{k,n}=\mathbbm{1}(O_n=k)\) indicates whether outcome \(k\) occurred, and
\(N\) is the number of held-out matches in the evaluation set. The Brier score ranges from
0, indicating perfect prediction accuracy, to a maximum of 2 when
predictions consistently assign probability one to incorrect outcomes, and
lower values indicate better predictive performance. 

To compare each specification with the vanilla model, we use the Brier
Skill Score of specification \(M\),
\begin{equation}
\mathrm{BSS}_M
=
100\left(
1 -
\frac{\mathrm{BS}_M}
{\mathrm{BS}_{0}}
\right),
\label{eq:bss}
\end{equation}
where \(\mathrm{BS}_M\) and \(\mathrm{BS}_0\) are the Brier scores of
specification \(M\) and of the vanilla specification, computed on the same held-out
matches. Positive values indicate an improvement over the vanilla specification, and
negative values indicate a deterioration.

The ranked probability
score (RPS) \citep{Epstein1969}, which also accounts for the ordering of the
three outcomes, is used as a secondary metric, and its definition and
results are reported in Section~S4 of the Supplementary
Material.

% The summaries in Figure~\ref{fig:ppc_fullseason} do not condition on the
% strength of the competing teams. For this reason, we also conduct conditional
% checks for the EPL, using the training samples available at the four
% full-season forecast origins for 2021/22-2024/25. To assess the dependence
% remaining after accounting for the fitted scoring intensities, we compare the
% observed correlation between home- and away-goal Pearson residuals with its
% posterior predictive distribution. The observed residual correlations are
% weakly negative. The simulated correlations are centred close to zero under
% the DP and DC models, while the BVP and DIBP models generally produce
% positive correlations, consistent with the nonnegative shared component
% \(\lambda_{3,n}\) in Equation~\eqref{eq:bvp_pmf}. These discrepancies are
% judged relative to the spread of the posterior predictive distributions
% rather than their centres alone.

% The same EPL checks are used to assess the draw frequency. The observed draw
% rate lies within the 90\% posterior predictive interval at all four origins
% under DP, at three under BVP, and at two under DIBP, and for DIBP in 2023/24
% it lies at the lower boundary of the interval. Because DIBP generally
% produces the highest predicted draw frequencies, it does not provide a
% consistent improvement in draw calibration. Moreover, the 90\% posterior
% credible interval for the DC low-score adjustment parameter contains zero at
% all four origins.

\subsubsection{Results across temporal prediction windows}
\label{sec:temporal_results}
Table~\ref{tab:pooled_brier_leagues} presents the main out-of-sample Brier
score results under the DP model. For each league and forecasting window,
match-level scores are combined across the four target seasons, from
2021/22 to 2024/25. Every fixture that remained unplayed at the
timestamp-specific forecast origin is included in the evaluation set.
 
Relative to the vanilla model, FECM achieves a lower pooled Brier score in 14
of the 15 league-window comparisons. The Brier Skill Score ranges from $0.1$
in La Liga to $3.3$ in the EPL in the second-half scenarios, and from $1.4$ in
Serie~A to $4.2$ in the EPL in the final-three-round scenarios. In the
second-half scenarios, however, most of this gain is already obtained by the
Elo-only specification, so the comparison with the vanilla model does not by
itself measure the contribution of the performance covariates.
 
Consequently, the comparison of central interest is between FECM and the
Elo-only specification. Over the second half of the season, adding the
performance covariates to the Elo-rating difference lowers the pooled Brier
score in the EPL, the Bundesliga, and Ligue~1, by at most $0.005$, and leaves
it unchanged in La Liga and Serie~A. Over the final three rounds, the Brier
score decreases in four leagues, by up to $0.009$ in Ligue~1, and is
unchanged in the EPL. In the final round, it decreases by $0.018$ in the EPL
but increases in La Liga and Serie~A. These pooled results do not imply an
improvement in every target season. Because each final-round comparison
contains only 36-40 matches per league across the four seasons, we
interpret these results descriptively.
The 2024/25 season results for all leagues are reported in Section~S4 of the Supplementary Material.
 
\begin{table}[!ht]
\centering
\caption{Brier scores under the DP model, pooled across the four target seasons (2021/22-2024/25).}
\label{tab:pooled_brier_leagues}
\small
\setlength{\tabcolsep}{5pt}
\renewcommand{\arraystretch}{1.06}
\begin{tabular}{llcccc}
\toprule
& & \multicolumn{4}{c}{\textbf{Brier score}} \\
\cmidrule(lr){3-6}
\textbf{Forecast window} &
\textbf{League} &
\textbf{Vanilla} &
\makecell{\textbf{Performance-}\\\textbf{only}} &
\makecell{\textbf{Elo-}\\\textbf{only}} &
\textbf{FECM} \\
\midrule

\multirow{5}{*}{Second half}
& EPL        & 0.579 & 0.561 & 0.565 & 0.560 \\
& Bundesliga & 0.623 & 0.619 & 0.620 & 0.618 \\
& La Liga    & 0.588 & 0.588 & 0.588 & 0.588 \\
& Serie A    & 0.612 & 0.609 & 0.611 & 0.611 \\
& Ligue 1    & 0.604 & 0.597 & 0.597 & 0.596 \\

\midrule
\multirow{5}{*}{Final three rounds}
& EPL        & 0.556 & 0.537 & 0.533 & 0.533 \\
& Bundesliga & 0.645 & 0.630 & 0.640 & 0.632 \\
& La Liga    & 0.629 & 0.624 & 0.619 & 0.617 \\
& Serie A    & 0.623 & 0.613 & 0.617 & 0.614 \\
& Ligue 1    & 0.594 & 0.579 & 0.589 & 0.580 \\

\midrule
\multirow{5}{*}{Final round}
& EPL        & 0.507 & 0.473 & 0.494 & 0.476 \\
& Bundesliga & 0.581 & 0.564 & 0.578 & 0.565 \\
& La Liga    & 0.680 & 0.674 & 0.663 & 0.665 \\
& Serie A    & 0.594 & 0.617 & 0.607 & 0.613 \\
& Ligue 1    & 0.608 & 0.597 & 0.603 & 0.595 \\

\bottomrule
\end{tabular}
\end{table}
\FloatBarrier
As an external benchmark, the forecasts of FECM are also compared with the
probabilities implied by bookmaker closing odds. Over the second half of the
season, the market consensus records a lower Brier score in all
league-season comparisons, while over the shorter windows, the comparison
varies across seasons. The construction of the market consensus and the
complete results are reported in Section~S5 of the
Supplementary Material.

To assess sensitivity to the model, we repeat the pooled
comparison under the Dixon--Coles model as well.
Table~\ref{tab:pooled_dc_brier_leagues} reports the results
using the same forecast origins and held-out fixtures as
the DP comparison in Table~\ref{tab:pooled_brier_leagues}.
For each league, forecast window, and specification, we pool scores across the four target seasons by assigning equal weight to each held-out match. We rank the specifications using the unrounded pooled scores and report the scores to three decimal places.

\begin{table}[!ht]
\centering
\caption{Brier scores under the Dixon--Coles (DC) model,
pooled across the four target seasons (2021/22--2024/25).}
\label{tab:pooled_dc_brier_leagues}

\small
\setlength{\tabcolsep}{5pt}
\renewcommand{\arraystretch}{1.06}

\begin{tabular}{llcccc}
\toprule
& & \multicolumn{4}{c}{\textbf{Brier score}} \\
\cmidrule(lr){3-6}
\textbf{Forecast window} & \textbf{League} &
\textbf{Vanilla} &
\makecell{\textbf{Performance-}\\\textbf{only}} &
\makecell{\textbf{Elo-}\\\textbf{only}} &
\textbf{FECM} \\
\midrule

\multirow{5}{*}{Second half}
& EPL        & 0.579 & 0.561 & 0.565 & 0.560 \\
& Bundesliga & 0.620 & 0.615 & 0.617 & 0.614 \\
& La Liga    & 0.588 & 0.588 & 0.589 & 0.588 \\
& Serie A    & 0.610 & 0.607 & 0.609 & 0.609 \\
& Ligue 1    & 0.605 & 0.598 & 0.598 & 0.597 \\

\midrule
\multirow{5}{*}{Final three rounds}
& EPL        & 0.556 & 0.538 & 0.534 & 0.533 \\
& Bundesliga & 0.640 & 0.625 & 0.635 & 0.626 \\
& La Liga    & 0.629 & 0.624 & 0.618 & 0.616 \\
& Serie A    & 0.624 & 0.613 & 0.617 & 0.615 \\
& Ligue 1    & 0.596 & 0.580 & 0.591 & 0.581 \\

\midrule
\multirow{5}{*}{Final round}
& EPL        & 0.509 & 0.474 & 0.495 & 0.477 \\
& Bundesliga & 0.584 & 0.568 & 0.580 & 0.568 \\
& La Liga    & 0.677 & 0.671 & 0.661 & 0.662 \\
& Serie A    & 0.598 & 0.622 & 0.611 & 0.617 \\
& Ligue 1    & 0.610 & 0.599 & 0.605 & 0.597 \\

\bottomrule
\end{tabular}
\end{table}
\FloatBarrier
Based on the unrounded Brier scores, the ranking of the four specifications is identical under DP and DC across all 15 league-window comparisons. For the second-half window, FECM achieves the lowest pooled Brier score in four of the five leagues, with the performance-only specification ranking first in Serie~A. Over the final three rounds, FECM ranks first in the EPL and La Liga, while the performance-only specification achieves the lowest score in the Bundesliga, Serie~A and Ligue~1.

The final-round results are more variable. Performance-only
performs best in the EPL and Bundesliga, Elo-only in La Liga,
vanilla in Serie~A and FECM in Ligue~1. These comparisons
contain only 36--40 matches per league across four seasons
and are interpreted descriptively. Overall, the pooled
findings are consistent across DP and DC, although the
differences between specifications are generally modest.
The pooled results do not imply improvement in every
individual target season.

\subsubsection{Ablation and sensitivity to model choice}
\label{sec:ablation}

We examine the 2024/25 second-half experiments separately
to compare the vanilla, performance-only, Elo-only and FECM
specifications under the DP and DC models. Within each league, the specifications use the same training
sample, forecast origin and held-out fixtures. Alongside the Brier score, we evaluate outcome
and scoreline log predictive densities within the
leave-future-out framework of \citet{Burkner2020}. For origin \(c\), we estimate the outcome and scoreline
leave-future-out expected log predictive densities as:
\begin{align*}
  \mathrm{LFO\text{-}ELPD}^{\mathrm{out}}_c
&=
\sum_{n\in\mathcal{H}_c}
\log p\!\left(O_n\mid\mathcal{T}_c,\mathbf{x}_n\right),
\\
\mathrm{LFO\text{-}ELPD}^{\mathrm{sc}}_c
&=
\sum_{n\in\mathcal{H}_c}
\log p\!\left(X_n,Y_n\mid\mathcal{T}_c,\mathbf{x}_n\right),  
\end{align*}
where \(\mathcal{T}_c\) and \(\mathcal{H}_c\) denote the training and future
held-out samples, respectively, and
\(p(O_n\mid\mathcal{T}_c,\mathbf{x}_n)=\widehat p_{O_n,n}\) as in
Equation~\eqref{eq:posterior_outcome_probabilities}. Each held-out block is evaluated from its fixed forecast origin,
without updating the model between held-out matches.
Comparisons are made within each league using the same fixtures. 
We report
\(\mathrm{LFOIC}_c=-2\,\mathrm{LFO\text{-}ELPD}_c\) for both quantities,
which places them on the deviance scale, where lower values indicate better
predictive performance. Tables~\ref{tab:ablation_2024_h2}
and~\ref{tab:ablation_dc_2024_h2} report outcome and
scoreline LFOIC for the four specifications under
DP and DC, respectively. 
% The outcome LFOIC favours FECM in the EPL, Elo-only in the
% Bundesliga and Ligue~1, performance-only in La Liga, and
% vanilla in Serie~A. Scoreline LFOIC favours the same
% specification in three leagues, but selects Elo-only
% rather than FECM in the EPL and performance-only rather
% than vanilla in Serie~A. Thus, the specification providing
% the best forecasts of match outcomes need not provide
% the best forecasts of exact scorelines, and no single
% specification performs best across all five leagues.
\begin{table}[htbp!]
\centering
\caption{Outcome and scoreline LFOIC of the four specifications under the
double-Poisson model for the 2024/25 second-half forecasting scenarios.
Outcome LFOIC evaluates the observed match result, and scoreline LFOIC the
observed home and away goal counts.}
\label{tab:ablation_2024_h2}
\small
\setlength{\tabcolsep}{4pt}
\renewcommand{\arraystretch}{1.04}
\begin{tabular}{llrr}
\toprule
& & \multicolumn{2}{c}{\textbf{LFOIC}} \\
\cmidrule(lr){3-4}
\textbf{League} & \textbf{Specification} &
\textbf{Outcome} & \textbf{Scoreline} \\
\midrule
\multirow{4}{*}{EPL}
& Vanilla          & 390.31 & 1150.65 \\
& Performance-only & 373.36 & 1127.10 \\
& Elo-only         & 370.36 & 1120.73 \\
& FECM             & 369.59 & 1121.77 \\
\midrule
\multirow{4}{*}{Bundesliga}
& Vanilla          & 332.30 & 933.48 \\
& Performance-only & 332.39 & 934.08 \\
& Elo-only         & 331.69 & 932.83 \\
& FECM             & 332.11 & 934.04 \\
\midrule
\multirow{4}{*}{La Liga}
& Vanilla          & 377.81 & 1069.50 \\
& Performance-only & 377.26 & 1068.92 \\
& Elo-only         & 377.97 & 1070.05 \\
& FECM             & 379.90 & 1072.99 \\
\midrule
\multirow{4}{*}{Serie A}
& Vanilla          & 372.89 & 1029.55 \\
& Performance-only & 374.29 & 1029.10 \\
& Elo-only         & 376.93 & 1031.99 \\
& FECM             & 376.17 & 1031.35 \\
\midrule
\multirow{4}{*}{Ligue 1}
& Vanilla          & 300.57 & 928.20 \\
& Performance-only & 299.20 & 923.49 \\
& Elo-only         & 294.44 & 920.42 \\
& FECM             & 298.27 & 924.40 \\
\bottomrule
\end{tabular}
\end{table}
\FloatBarrier
% As shown in Table~\ref{tab:ablation_dc_2024_h2}, replacing
% DP with DC does not change the preferred specifications.
% Based on outcome LFOIC, FECM is preferred in the EPL,
% Elo-only in the Bundesliga and Ligue~1, performance-only
% in La Liga, and vanilla in Serie~A. For scoreline LFOIC,
% both likelihoods favour Elo-only in the EPL and
% performance-only in Serie~A. These results suggest that
% the league-specific differences in the predictive value
% of covariates are not driven by the choice between the
% DP and DC likelihoods.
\begin{table}[!htbp]
\centering
\caption{Outcome and scoreline LFOIC of the four specifications
under the Dixon--Coles model for the 2024/25 second-half
forecasting scenarios. Outcome LFOIC evaluates the observed
match result, and scoreline LFOIC the observed home and away
goal counts.}
\label{tab:ablation_dc_2024_h2}

\small
\setlength{\tabcolsep}{4pt}
\renewcommand{\arraystretch}{1.04}
\begin{tabular}{llrr}
\toprule
& & \multicolumn{2}{c}{\textbf{LFOIC}} \\
\cmidrule(lr){3-4}
\textbf{League} & \textbf{Specification} &
\textbf{Outcome} & \textbf{Scoreline} \\
\midrule
\multirow{4}{*}{EPL}
& Vanilla          & 390.44 & 1151.12 \\
& Performance-only & 373.47 & 1127.73 \\
& Elo-only         & 370.38 & 1121.17 \\
& FECM             & 369.52 & 1122.19 \\
\midrule
\multirow{4}{*}{Bundesliga}
& Vanilla          & 329.63 & 932.20 \\
& Performance-only & 329.72 & 932.97 \\
& Elo-only         & 328.89 & 931.51 \\
& FECM             & 329.42 & 932.90 \\
\midrule
\multirow{4}{*}{La Liga}
& Vanilla          & 377.92 & 1070.54 \\
& Performance-only & 377.31 & 1069.80 \\
& Elo-only         & 378.06 & 1071.10 \\
& FECM             & 380.04 & 1073.99 \\
\midrule
\multirow{4}{*}{Serie A}
& Vanilla          & 371.85 & 1029.73 \\
& Performance-only & 373.18 & 1029.52 \\
& Elo-only         & 375.89 & 1032.51 \\
& FECM             & 375.01 & 1031.74 \\
\midrule
\multirow{4}{*}{Ligue 1}
& Vanilla          & 301.81 & 928.23 \\
& Performance-only & 300.53 & 923.72 \\
& Elo-only         & 295.55 & 920.53 \\
& FECM             & 299.51 & 924.56 \\
\bottomrule
\end{tabular}
\end{table}

The preferred specifications are the same under DP and DC
in the 2024/25 second-half experiments. Outcome LFOIC favours
FECM in the EPL, Elo-only in the Bundesliga and Ligue~1,
performance-only in La Liga, and vanilla in Serie~A.
Scoreline LFOIC agrees with these selections in three leagues,
but favours Elo-only in the EPL and performance-only in
Serie~A. Thus, the preferred specification depends on the
league and the predictive quantity being evaluated, while
these selections remain unchanged between the two models.

To assess sensitivity to the decay weights selected in
Section~\ref{sec:covariate_construction}, we repeat the
2024/25 EPL second-half experiment under the DP model
using the common value \(\rho=0.10\) for all six indicators.
This was the most frequently selected weight across the
EPL indicator-origin combinations and is used as a
representative choice rather than an optimal value for
every indicator. The absolute differences in Brier score
and outcome LFOIC were \(0.0005\) and \(0.10\), respectively.

% For the 2024/25 EPL second-half scenario under the DP model, the
% hierarchical scales decrease under both standalone specifications. Relative
% to the vanilla model, the performance-only specification reduces
% \(\sigma_{\mathrm{att}}\) from \(0.246\) to \(0.156\) and
% \(\sigma_{\mathrm{def}}\) from \(0.159\) to \(0.054\). The Elo-only
% specification produces greater reductions, to \(0.096\) and \(0.024\),
% respectively. These reductions indicate that both recent performance and
% Elo-rated strength account for variation otherwise represented by the latent
% team effects. The slightly larger attack scale in FECM than in the Elo-only
% specification also illustrates that these conditional variance components
% are estimated jointly and need not decrease monotonically as predictors are
% added. The defensive scale is notably stable across the Elo-based
% specifications, remaining between \(0.023\) and \(0.024\), while the attack
% scale varies more. This pattern is consistent with Elo capturing variation
% that the vanilla model otherwise represents through the latent defensive
% effects. However, the hierarchical scales are estimated jointly with the
% covariate effects and do not identify a unique explanation for the
% differential shrinkage.
 
\subsection{League-table simulations}
\label{sec:league_table_comparisons}
We compare predicted final points and league positions under the vanilla,
performance-only, Elo-only, and FECM specifications of the DP model across
five leagues. The analysis uses the 2024/25 second-half fixed-origin
scenario. For each specification, 8,000 posterior predictive league tables
are constructed by retaining results known at the forecast origin and
simulating the remaining fixtures. Teams receive three points for a win, one
for a draw, and zero for a loss. Positions are determined using
league-specific score-based rules.
 
\begin{sidewaysfigure}[htbp!]
\centering
\includegraphics[
  width=\textheight,
  height=0.85\textwidth,
  keepaspectratio
]{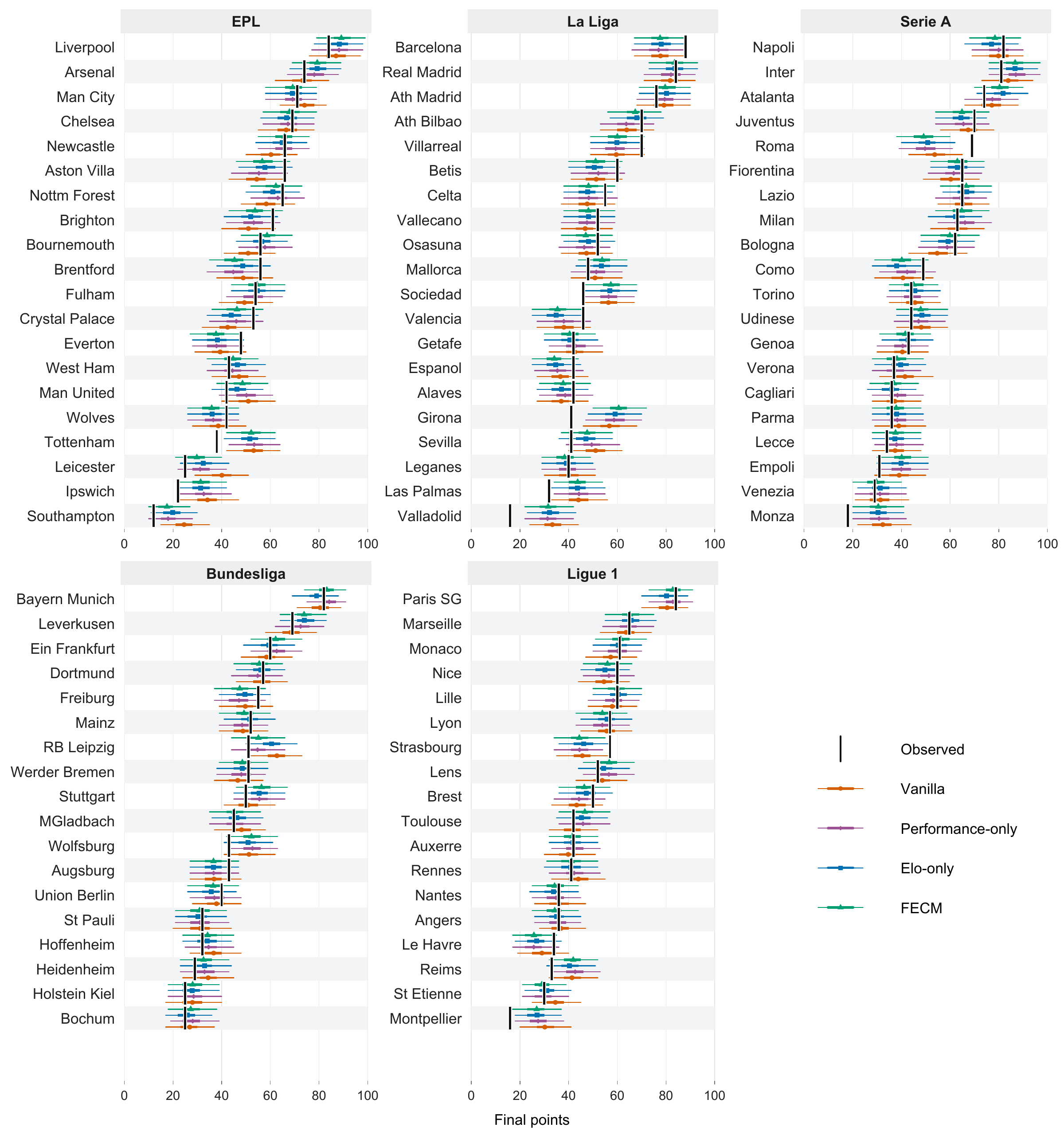}
\caption{Posterior predictive final points for the 2024/25
second-half forecasting scenario across five leagues under
the DP model. Coloured symbols indicate posterior
predictive means for the vanilla attack-defence,
performance-only, Elo-only and FECM specifications.
Thick and thin bars show 50\% and 95\% posterior predictive
intervals, respectively. Black ticks indicate observed final points. Teams are ordered
by observed final position.}

\label{fig:league_points_comparison}
\end{sidewaysfigure}

Figure~\ref{fig:league_points_comparison} compares observed final points with
posterior predictive means and central 50\% and 95\% predictive intervals.
The corresponding comparison of ranking positions is presented in
Figure~S2 in Section~S3.1 of the Supplementary Material.
 
The specifications produce similar predictions for many teams, but notable
discrepancies remain. For example, all four overpredict Tottenham's and
Girona's final points and underpredict Roma's.

\FloatBarrier
\section{Discussion}\label{sec6}

This study investigated the predictive value of lagged performance indicators when combined with team ratings across five leagues and three forecasting windows. Under both DP and
DC, FECM achieves lower pooled Brier scores than vanilla in 14 of the 15 league-window comparisons and than Elo-only in 13. However, the improvements are generally modest,
and FECM is not always the best-performing specification. Lower pooled Brier scores do not necessarily translate into improvements in every individual target season. Overall, the benefits of incorporating recent performance
information vary with the forecasting setting.

The 2024/25 second-half ablation further highlights differences in the predictive value of covariates across leagues. Under DP, FECM achieves lower Brier scores than Elo only in the EPL and, to a lesser extent, in Serie~A,
but higher scores in the remaining three leagues. FECM performs best in the EPL, Elo-only in Ligue~1, performance-only in La Liga, and vanilla in Serie~A. In the Bundesliga, the differences between specifications
are small. These results suggest that combining team ratings with recent-performance indicators does not necessarily improve forecasts relative to using either
source alone. 

% The ablation assesses the predictive performance of each specification rather than isolating the individual contribution of each covariate group.

In the 2024/25 EPL second-half scenario, both standalone specifications
produce smaller hierarchical scales than the vanilla specification, with
Elo producing the greater reduction, and the latent team effects move
towards zero under FECM in the EPL, La Liga, and Ligue~1
({Section~S2 of the Supplementary Material}).
\citet{Whitaker2021} observed a comparable effect after accounting for
player-level abilities, whereas our indicators use only matches completed
before the forecast origin. Smaller scales indicate less residual
between-team heterogeneity conditional on the covariates, but, because
hierarchical football models may shrink extreme team effects too strongly
towards the league average (Section~\ref{sec:bayesian_hierarchical}), they
should not be interpreted in isolation. In the EPL, the reductions are
accompanied by better predictive scores, with FECM lowering the Brier score
from \(0.620\) to \(0.581\) and the RPS from \(0.224\) to \(0.205\)
relative to the vanilla specification.

% Within each league, the ordering of the four specifications is broadly
% unchanged under the DC, BVP, and DIBP models
% (Table~\ref{tab:cross_league_likelihood_brier_2024}), and the differences
% between leagues persist under all of them. 
The pooled ordering of the four specifications is unchanged between DP and DC in all 15 league-window comparisons (Tables~\ref{tab:pooled_brier_leagues}
and~\ref{tab:pooled_dc_brier_leagues}). The 2024/25 second-half LFOIC comparisons also identify the same preferred specifications under both likelihoods (Tables~\ref{tab:ablation_2024_h2}
and~\ref{tab:ablation_dc_2024_h2}), although outcome and
scoreline LFOIC favour different specifications in the
EPL and Serie~A. Posterior predictive checks describe features of the outcome distribution that average predictive scores may not capture \citep{GelmanMengStern1996,Gabry2019}. In the in-sample posterior predictive check for the 2024/25 season, the draw frequency is reproduced closely in La Liga, underpredicted most clearly in Serie~A, and overpredicted in Ligue~1 (Figure~\ref{fig:ppc_fullseason}b). Table~S1 of the Supplementary Material reports rank-normalised
\(\widehat{R}\) and bulk and tail effective sample sizes
\citep{Vehtari2021} for the 2024/25 vanilla and FECM
double-Poisson fits. The reported diagnostics indicate
satisfactory convergence and sampling efficiency for these parameter groups (Section~S1 of the Supplementary Material).

In the league-table simulations (Figure~\ref{fig:league_points_comparison}
and Figure~S2 of the Supplementary Material), the four specifications give
similar final points for many teams, and adding covariates does not
consistently bring predictions closer to the observed totals. All four
overpredict the final points of Tottenham and Girona and underpredict those
of Roma. Such discrepancies may reflect changes during the held-out period
that predictors frozen at the forecast origin cannot capture. Player
availability and commitments in other competitions are not modelled,
although their contribution to these errors has not been tested. The
comparison with bookmaker closing probabilities
Table~S4 of the Supplementary Material) does not use
identical information sets, since closing odds may incorporate information
arriving after the model's forecast origin.

Several limitations qualify these conclusions. First, the analysis covers
five major European leagues, so the findings may not apply to lower
divisions or other competitions. Newly promoted teams also have limited
top-flight history, which lower-division data could help to address.
Second, the results do not establish that all six indicators are
necessary, and a smaller covariate set may perform comparably. Third, the
EWMA weights maximise the training-sample correlation with goal difference
rather than the scoring rules used for evaluation, their uncertainty is not
propagated into the Bayesian analysis, and the common-weight sensitivity
check covers only the 2024/25 EPL second-half scenario. Fourth, under the
fixed-origin design, form measures and ratings cannot capture changes
during the held-out window, particularly over longer windows. An
opportunity for future research could be a rolling-origin evaluation that
updates forecasts after each completed match, together with expected
goals, shot-level information, or player availability when such data
become available.

Taken together, the results suggest that recent-performance measures can complement Elo ratings, although their predictive value varies across leagues and forecasting
windows.  The pooled gains are generally modest, and simpler specifications remain competitive in several settings. Similar conclusions under DP and DC suggest
that these findings are not specific to one model. The value of additional performance information should
therefore be evaluated for the forecasting setting of interest rather than assumed.

Finally, the historical training period includes seasons affected by
COVID-19 interruptions and changes in playing conditions,
including the early termination of Ligue~1 in 2019/20
\citep{PremierLeague2020Covid,ConseilEtat2020Ligue1}.
Such changes may limit comparability across seasons, but
their effects on forecast accuracy are not separately
assessed in this study.

\section*{Supplementary material}
Additional tables, figures, and model diagnostics are available as a
separate PDF on the arXiv page for this article.

\end{document}